\documentclass[journal=jpclcd,manuscript=letter]{achemso}

\usepackage[T1]{fontenc}       
\usepackage{amsmath,amssymb}
\usepackage{graphicx}
\usepackage{dblfloatfix}
\usepackage{placeins}
\usepackage{xcolor}

\newcommand*{\as}[1]{\textcolor{black}{ #1}}

\author{Amitav Sahu}
\email{amitav.sahu@chem.lu.se}
\author{T\~onu Pullerits}
\email{tonu.pullerits@chem.lu.se}
\affiliation{Division of Chemical Physics and NanoLund, Lund University, Box 124, 221 00 Lund, Sweden}

\title{Tracking Two-Dimensional Spectral Diffusion with Fluorescence-Detected Pump--Probe Spectroscopy}

\begin{document}
	\begin{tocentry}
		\includegraphics[width=3.25in,height=1.75in,keepaspectratio]{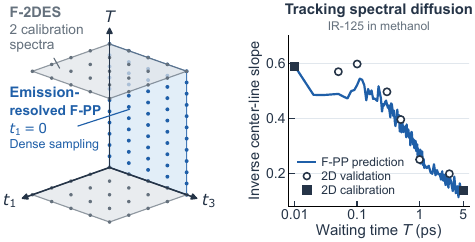}
	\end{tocentry}
	\begin{abstract}
		Fluorescence-detected two-dimensional electronic spectroscopy (F-2DES) probes excitation--detection frequency correlations but requires scanning two coherence delays at each waiting time. Setting one coherence delay to zero yields fluorescence-detected pump--probe (F-PP) spectra that represent projections of the 2D spectrum, losing direct information on its frequency correlation. We show that spectral diffusion dynamics, quantified by the inverse center-line slope (IvCLS), can be predicted from the emission-resolved F-PP projection. Guided by the linear-response connection between Stokes-shift relaxation and frequency correlations, we calibrate the measured emission-peak trajectory using only two full F-2DES spectra. For IR-125 in methanol and 2-propanol, the calibrated trajectory predicts six withheld IvCLS measurements per solvent, with root-mean-square deviations of approximately 0.049 in both solvents. Predictions are most reliable when calibration points span a substantial emission-peak shift. This approach enables denser spectral diffusion measurements with approximately 20-fold fewer delay points, while retaining the sensitivity and microscopy compatibility of fluorescence detection.
	\end{abstract}
	
	Fluctuations of the local molecular environment continuously modulate the electronic transition energies of chromophores. The resulting spectral diffusion reflects how rapidly a system loses memory of its initial energetic configuration and is characterized by the frequency–frequency correlation function (FFCF), $C(t)=\langle\delta\omega(t)\delta\omega(0)\rangle$, where $\delta\omega(t)$ denotes the deviation of the transition frequency from its equilibrium mean\cite{Mukamel1995,Kubo1969,FlemingCho1996}. These fluctuations govern optical line broadening and solvation dynamics and influence excitation energy transport and solvent-coupled electron-transfer processes\cite{FlemingCho1996,Marcus1986,IshizakiFleming2009JCP}. Resolving their time scales is therefore important for understanding how molecular environments shape excited state dynamics.
	
	Two-dimensional electronic spectroscopy (2DES) provides a powerful means of probing these fluctuations by correlating excitation and detection frequencies at a controlled waiting time ($T$)\cite{FaederJonas1999,Jonas2003,Cho2008}. When transition frequencies retain memory of their initial values, the corresponding two-dimensional (2D) spectral features are elongated along the diagonal; as this memory decays, their frequency correlation decreases. The evolution of the 2D line shape thus provides access to spectral diffusion dynamics, as demonstrated for the photosynthetic pigments chlorophyll a and b in solution\cite{Wells2013,Khyasudeen2019}. A widely used measure is the center-line slope (CLS), or its axis exchanged counterpart, the inverse center-line slope (IvCLS), which tracks the normalized FFCF approximately under suitable line shape and response conditions\cite{Kwak2007,Kwak2008,Roy2011,Sanda2015,Guo2015,Nowakowski2018,Do2019}. Complementary information on spectral diffusion has long been obtained through three pulse photon-echo peak-shift measurements, which probe the waiting time dependent displacement of the rephasing echo without requiring a complete 2D spectrum and, under suitable conditions, reflect the same underlying solvent relaxation as the dynamic Stokes shift\cite{Cho1996,ParkJoo2009,Oh2011}.
	
	Action-detected 2DES extends multidimensional spectroscopy to population-sensitive observables using collinear, phase-modulated pulse sequences\cite{Tekavec2007,Nardin2013,Karki2014,Tiwari2018,Agathangelou2021,Sahu2023,Bolzonello2026}. In fluorescence-detected 2DES (F-2DES), instead of detecting a weak emitted nonlinear optical field, the experiment isolates phase-dependent contributions to the fluorescence signal, offering high sensitivity and compatibility with microscopy. These capabilities have enabled spatially resolved 2D spectroscopy of photosynthetic complexes\cite{Tiwari2018}, measurements at low chromophore concentrations\cite{Sahu2023}, and more recently, 2D electronic spectroscopy of individual molecules\cite{Jana2024}. The information content of fluorescence-detected spectra nevertheless depends on the relative contributions of nonlinear response pathways and subsequent excited-state dynamics, making careful interpretation of the resulting spectra essential\cite{Kuhn2020,Javed2024,Ghosh2026,Edo2026JPCl}.
	
	Despite these advantages, acquiring a complete F-2DES spectrum requires independent scans of both coherence delays, $t_1$ and $t_3$, for each waiting time $T$. A waiting-time series therefore involves sampling a three-dimensional $(t_1,t_3,T)$ delay space. In the present experiment, each full 2D spectrum requires a $28\times28$ coherence delay grid, making densely sampled relaxation measurements particularly demanding. Several strategies have been developed to accelerate multidimensional spectroscopy, including nonuniform and compressive sampling\cite{Spencer2016,Roeding2017}, rapid interferometric scanning\cite{Agathangelou2021}, and continuous delay acquisition\cite{Sahu2023}. These approaches reduce acquisition requirements while retaining the goal of obtaining the multidimensional spectral response. Projection--slice approaches have also exploited selected diagonal and cross-diagonal time domain trajectories to extract line broadening and spectral diffusion information without acquiring the complete 2D spectrum\cite{Diederich2018,PerezCundiff2025}.
	
	A different route to dimensionality reduction is to fix one coherence delay at zero. Setting $t_3=0$ yields excitation-resolved fluorescence-detected pump--probe (F-PP) spectroscopy, whereas $t_1=0$ gives its emission-resolved counterpart\cite{Maly2021,Charvatova2025}. These measurements correspond to frequency axis projections of the full absorptive F-2DES spectrum \cite{FaederJonas1999,Jonas2003}. Unlike diagonal and cross-diagonal approaches, however, these projections do not directly reveal the excitation--detection frequency correlation that determines the tilt of the 2D line shape. F-PP spectroscopy has been established as a sensitive probe of excited-state dynamics \cite{Maly2021}, with recent work demonstrating its ability to resolve ultrafast dynamic Stokes shifts \cite{Hao2025}. This raises a central question: can the waiting time evolution of a two-dimensional frequency correlation metric nevertheless be inferred from these reduced dimensional measurements?
	
	Here, we investigate this question using IR-125 in methanol and 2-propanol. We first examine the relationship between the zero-delay F-PP projections and the full F-2DES spectrum, and the connection between emission-peak relaxation and spectral diffusion. We then use the measured F-PP emission-peak trajectory, calibrated with only two full F-2DES spectra, to predict the IvCLS dynamics and validate them against withheld 2D measurements.
	
	\begin{figure}[t!]
		\centering
		\includegraphics[width=\textwidth]{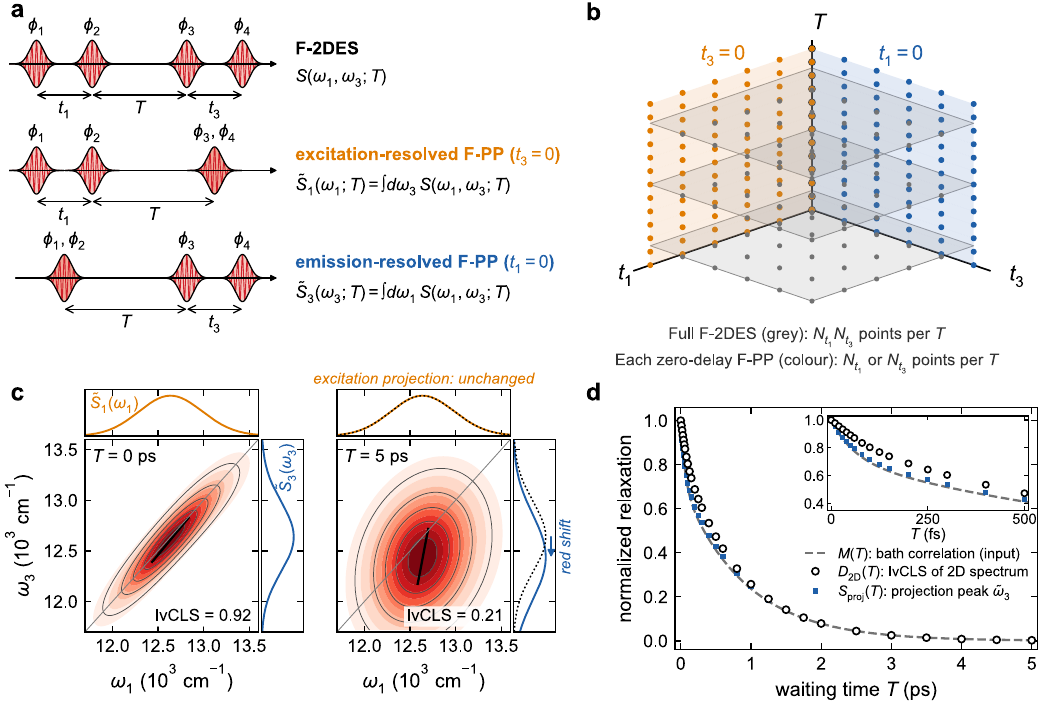}
		\caption{\footnotesize \textbf{Zero-delay projections of F-2DES and their relation to spectral diffusion.} (a) Collinear phase modulated fluorescence-detected two-dimensional electronic spectroscopy (F-2DES) and the two fluorescence-detected pump--probe (F-PP) pulse sequences. Setting $t_3=0$ gives the excitation-resolved projection $\widetilde{S}_1(\omega_1;T)$, whereas setting $t_1=0$ gives the emission-resolved projection $\widetilde{S}_3(\omega_3;T)$. (b) Schematic sampling of the $(t_1,T,t_3)$ delay space. Full F-2DES samples a two-dimensional coherence delay grid at each $T$ (grey), the F-PP measurements sample the $t_3 = 0$ (orange) or $t_1 = 0$ (blue) planes. (c) Simulated absorptive F-2DES spectra at $T=0$ and $5$ ps, with their corresponding excitation (orange, top) and emission (blue, right) projections. Black lines are inverse center lines, with slopes (IvCLS) decreasing from $0.92$ to $0.21$. Grey lines mark the diagonal. Dotted curves accompanying the 5 ps spectrum show the corresponding projections at $T=0$. Spectra and marginal projections are normalized independently for display. (d) Normalized input bath memory $M(T)$ (grey dashed line), simulated IvCLS relaxation $D_{\mathrm{2D}}(T)$ (open circles), and emission peak relaxation $S_{\mathrm{proj}}(T)$ (blue squares), defined in eq.~\ref{eq:3}. The inset highlights the first 500 fs. Simulation details and parameters are provided in \as{Section~S3 of the Supporting Information}.}
	\label{fig:fig1}
\end{figure}

Figure~\ref{fig:fig1} illustrates how the full F-2DES measurement relates to its reduced dimensional F-PP counterparts. In F-2DES, four collinear, phase-modulated pulses generate a nonlinear fluorescence response as a function of two coherence delays, $t_1$ and $t_3$, and the waiting time $T$ (Figure~\ref{fig:fig1}a). Fourier transformation along both coherence delays yields the 2D spectrum $S(\omega_1,\omega_3;T)$. Fixing $t_3=0$ and scanning $t_1$ yields the excitation-resolved F-PP spectrum, whereas fixing $t_1=0$ and scanning $t_3$ yields its emission-resolved counterpart. The projection--slice theorem relates these zero-delay measurements to the frequency marginals of the full 2D spectrum \cite{FaederJonas1999,Jonas2003}:
\begin{equation}
	\begin{aligned}
		\widetilde S_1(\omega_1;T)
		&=\int\!d\omega_3\,S(\omega_1,\omega_3;T)
		\propto\mathcal F_{t_1}\!\left[R(t_1,T,0)\right],\\
		\widetilde S_3(\omega_3;T)
		&=\int\!d\omega_1\,S(\omega_1,\omega_3;T)
		\propto\mathcal F_{t_3}\!\left[R(0,T,t_3)\right].
	\end{aligned}
	\label{eq:1}
\end{equation}
Here $R$ denotes the appropriately combined and phased rephasing and non-rephasing response; the proportionality accounts for Fourier normalization. As shown in Figure~\ref{fig:fig1}b, full F-2DES requires $N_{t_1}N_{t_3}$ coherence delay points per waiting time, whereas either F-PP projection requires only $N_{t_1}$ or $N_{t_3}$ points. Crucially, however, the two frequency marginals do not independently determine the excitation--detection frequency correlation that gives rise to the 2D line-shape tilt.

To identify which dynamical information survives this dimensional reduction, we consider a single optically active electronic transition coupled to a Gaussian bath, described within the second-order cumulant formalism\cite{MukamelLoring1986,Mukamel1995}. Its real FFCF is written as $C(T)=\Delta_{\mathrm d}^{2}M(T)+\Delta_{\mathrm s}^{2}$, where $\Delta_{\mathrm d}^{2}$ and $\Delta_{\mathrm s}^{2}$ represent the variances of the dynamic and effectively static frequency fluctuations, respectively, and $M(T)$ is the normalized bath memory with $M(0)=1$. These fluctuations enter the optical response through the complex line shape function $g(t)$, whose real part governs dephasing and spectral broadening, while its imaginary part generates the phase associated with bath-induced frequency relaxation.

In fluorescence detection, the two excited state absorption (ESA) pathways enter with opposite signs and cancel when a doubly excited molecule yields, on average, as many emitted photons as a singly excited one ($\Gamma=1$)\cite{Kuhn2020,MalyMancal2018,Maly2021,Maly2023}. For an isolated molecular dye such as IR-125, internal conversion from higher excited states to the emitting state makes this limit plausible, provided that competing relaxation channels are negligible; here we adopt it as a modeling assumption rather than an experimentally verified condition. We therefore retain ground state bleach (GSB) and stimulated emission (SE) in the illustrative response model (\as{pathway diagrams in Supporting Information, Section~S2}). To identify how the two zero-delay projections retain bath dynamics, we first examine the SE pathways. Omitting optical carrier phases and amplitude prefactors, their rephasing (Re) and non-rephasing (NRe) responses reduce to (\as{derivation in Supporting Information, Section~S3}):
\begin{equation}
	\begin{aligned}
		r_{\mathrm{SE}}^{\mathrm{R,NR}}(t_1,T,0)
		&=\left\{e^{-g^*(t_1)},\,e^{-g(t_1)}\right\},\\
		r_{\mathrm{SE}}^{\mathrm{R,NR}}(0,T,t_3)
		&=e^{-g^*(t_3)}e^{2i[\operatorname{Im}g(T)-\operatorname{Im}g(T+t_3)]}.
	\end{aligned}
	\label{eq:2}
\end{equation}
The GSB pathways are likewise independent of $T$ at $t_3=0$, while at $t_1=0$ they reduce to $e^{-g(t_3)}$ (Supporting Information, Section~S3). Thus, in the impulsive limit, the excitation-resolved projection is independent of waiting time because the explicit $T$ dependence cancels from both GSB and SE. In contrast, the emission-resolved projection retains a waiting time dependent phase through SE, producing a dynamic red shift, while the GSB contribution remains stationary. This asymmetry is illustrated in Figure~\ref{fig:fig1}c: as the excitation--detection frequency correlation decays, the excitation projection remains unchanged, whereas the emission projection shifts to lower frequency.

For a harmonic Gaussian bath with linear system--bath coupling, linear response relates the normalized relaxation of the mean excited-state energy gap to the dynamic frequency memory $M(T)$\cite{FlemingCho1996,MaroncelliFleming1988,BagchiJana2010}. The same bath fluctuations govern the loss of excitation--detection frequency correlation in the 2D spectrum, providing a physical connection between the two observables. However, the emission-projection peak represents the maximum of the combined GSB--SE signal, rather than the \emph{mean} energy gap relaxation itself. We therefore compare the input bath memory with experimentally accessible observables extracted from the simulated spectra:
\begin{equation}
	\begin{aligned}
		D_{\mathrm{2D}}(T)&=\frac{I(T)-I(\infty)}{I(0)-I(\infty)},\\
		S_{\mathrm{proj}}(T)&=\frac{\widetilde\omega_3(T)-\widetilde\omega_3(\infty)}{\widetilde\omega_3(0)-\widetilde\omega_3(\infty)},
	\end{aligned}
	\label{eq:3}
\end{equation}
where $I(T)=\mathrm{IvCLS}(T)$ is the inverse center-line slope extracted from the full 2D spectrum and $\widetilde\omega_3(T)$ is the peak frequency of the emission projection. We obtain the IvCLS from the excitation frequency centers of slices at fixed detection frequency, reducing sensitivity to the GSB--SE separation along $\omega_3$\cite{Sanda2015}. The values at $T\to\infty$ denote the fully relaxed limit, in which the dynamic correlation has decayed, $M(T)\to0$, and only the static contribution $\Delta_{\mathrm s}^2$ remains. The normalization in eq~\ref{eq:3} therefore gives unity at $T=0$ and zero in the fully relaxed limit. Figure~\ref{fig:fig1}d shows that $S_{\mathrm{proj}}(T)$ closely follows the input $M(T)$ (maximum absolute deviation $0.022$), whereas $D_{\mathrm{2D}}(T)$ exhibits a larger early time deviation (maximum $0.108$ near $125$~fs). Thus, although both observables reflect the same underlying bath relaxation, they are not identical measures of the bath memory: the IvCLS depends on the evolving 2D line shape, while the emission projection peak tracks a spectral shift of the overlapping GSB--SE contributions.


An approximate relationship between these observables can be understood in a simple limiting picture. For a bivariate Gaussian 2D band with marginal widths $\sigma_1(T)$ and $\sigma_3(T)$ and excitation--detection correlation coefficient $c(T)$, the inverse center-line slope is $I(T)=c(T)\sigma_1(T)/\sigma_3(T)$. In the slow-modulation limit, $c(T)\simeq[\Delta_{\mathrm d}^2 M(T)+\Delta_{\mathrm s}^2]/[\Delta_{\mathrm d}^2+\Delta_{\mathrm s}^2]$\cite{Sanda2015,Kwak2007}. If the ratio of marginal widths varies weakly with $T$, the IvCLS therefore consists approximately of a static offset and a component proportional to $M(T)$. Independently, linear response theory relates the
SE energy-gap relaxation to the same $M(T)$\cite{Onsager1931,Kubo1966,FlemingCho1996,MaroncelliFleming1988}. When GSB and SE overlap sufficiently and their effective relative weights vary weakly, the combined emission projection peak can follow $M(T)$ approximately linearly. Eliminating the common bath relaxation then suggests $I(T)\simeq a+b\widetilde\omega_3(T)$. The calibration coefficients account approximately for the effects of static disorder, GSB--SE overlap, pulse-spectrum weighting, spectral resolution, and the IvCLS extraction procedure.

Rather than calculating $a$ and $b$ from an idealized line-shape model, we determine them experimentally using only two full F-2DES spectra acquired at calibration times $T_a$ and $T_b$. This gives the predicted IvCLS at any waiting time,
\begin{equation}
	\widehat I(T)=I_a+(I_b-I_a)
	\frac{\widetilde\omega_3(T)-\widetilde\omega_3(T_a)}
	{\widetilde\omega_3(T_b)-\widetilde\omega_3(T_a)},
	\label{eq:4}
\end{equation}
where $I_a=\mathrm{IvCLS}(T_a)$ and $I_b=\mathrm{IvCLS}(T_b)$ are the values extracted from the full F-2DES spectra at the two calibration waiting times, and $\widetilde\omega_3(T_a)$ and $\widetilde\omega_3(T_b)$ are the emission-resolved F-PP peak frequencies. The independently measured emission-resolved F-PP peak trajectory supplies the waiting-time dependence, while the two full F-2DES measurements determine its scale and offset. Importantly, the experimental prediction requires neither the bath parameters nor an assumed single- or multiexponential relaxation function. Equation~\ref{eq:4} is therefore a calibrated approximation, whose validity can be assessed independently using F-2DES measurements excluded from the calibration. To test this relationship experimentally, we first establish the full F-2DES spectral-diffusion benchmark for IR-125 in methanol and 2-propanol, before comparing its IvCLS dynamics with the independently measured F-PP projections.

\begin{figure}[ht!]
	\centering
	\includegraphics[width=\textwidth]{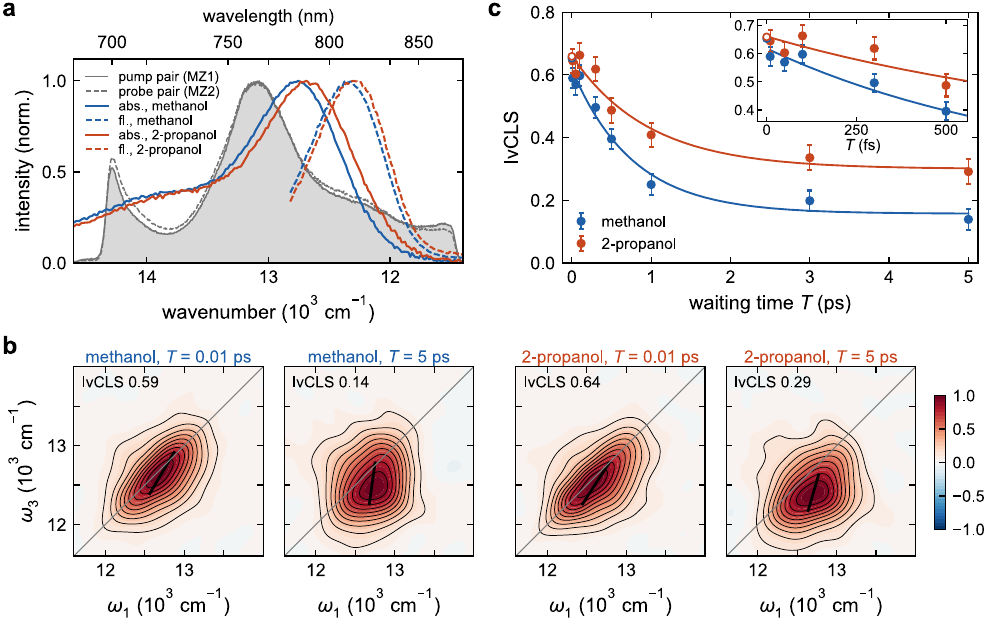}
	\caption{\footnotesize \textbf{Full F-2DES benchmark of IR-125 in methanol and 2-propanol.} (a) Steady state absorption (solid) and fluorescence (dashed) spectra of IR-125 in methanol (blue) and 2-propanol (red), together with the laser spectra of the pump pulse pair (grey shaded) and probe pulse pair (grey dashed) measured at the sample position. All spectra are normalized individually. (b) Representative absorptive F-2DES spectra at $T=10$~fs and 5~ps in both solvents. Each spectrum is normalized to its positive maximum; contours are drawn at 10\% intervals. Grey lines mark the diagonal, and black lines show the inverse center lines obtained from Gaussian fits to excitation frequency slices at fixed detection frequency, with the corresponding IvCLS values indicated. (c) Waiting time dependence of the IvCLS in methanol and 2-propanol. Solid lines are single exponential fits, $I(T)=C+A\exp(-T/\tau)$, for $T\geq10$~fs (\as{fit parameters in Supporting Information, Section~S4, Table~S3}). Open symbols at $T=0$ are excluded from the fits. Displayed error bars indicate the residual standard deviations about the respective fits. The inset highlights the first 500~fs.}
	\label{fig:fig2}
\end{figure}
The experimental measurements were performed using a collinear, phase-modulated F-2DES setup, described in detail in the Supporting Information, Section~S1. The linear absorption maximum shifts slightly from 784~nm in methanol to 788~nm in 2-propanol, consistent with the weak solvatochromism previously reported for IR-125\cite{Yu2002}. The corresponding fluorescence maxima occur at 809 and 813~nm, giving similar steady state Stokes shifts of approximately 390~cm$^{-1}$ (Figure~\ref{fig:fig2}a). The broadband excitation laser spectrum overlaps the principal absorption band in both solvents.

The measured absorptive F-2DES spectra exhibit pronounced diagonal elongation at early waiting times, which progressively diminishes as the excitation--detection frequency correlation decays (Figure~\ref{fig:fig2}b). This spectral diffusion is quantified by the IvCLS (Figure~\ref{fig:fig2}c), which decreases between $T=10$~fs and 5~ps from 0.59 to 0.14 in methanol and from 0.64 to 0.29 in 2-propanol. Single exponential fits yield relaxation times of $768\pm144$~fs and $971\pm303$~fs, with residual slopes of $0.16\pm0.03$ and $0.30\pm0.03$, respectively. While the relaxation times agree within uncertainty, the larger residual IvCLS in 2-propanol indicates more persistent frequency correlations, consistent with a greater contribution from static or slowly relaxing spectral inhomogeneity. Thus, the similar steady state Stokes shifts do not imply identical persistence of frequency correlations. Long-lived frequency correlations have also been reported for IR-125 in polar solvents using three-pulse photon-echo peak-shift spectroscopy\cite{ParkJoo2009}. The IvCLS extraction procedure and the robustness of the resulting relaxation trends to the center-line fitting threshold are described in \as{Supporting Information, Section~S4}. These full F-2DES measurements provide the reference for testing whether the independently measured F-PP emission peak trajectory can reproduce the IvCLS dynamics without assuming a particular temporal relaxation function.

\begin{figure}[t!]
	\centering
	\includegraphics[width=\textwidth]{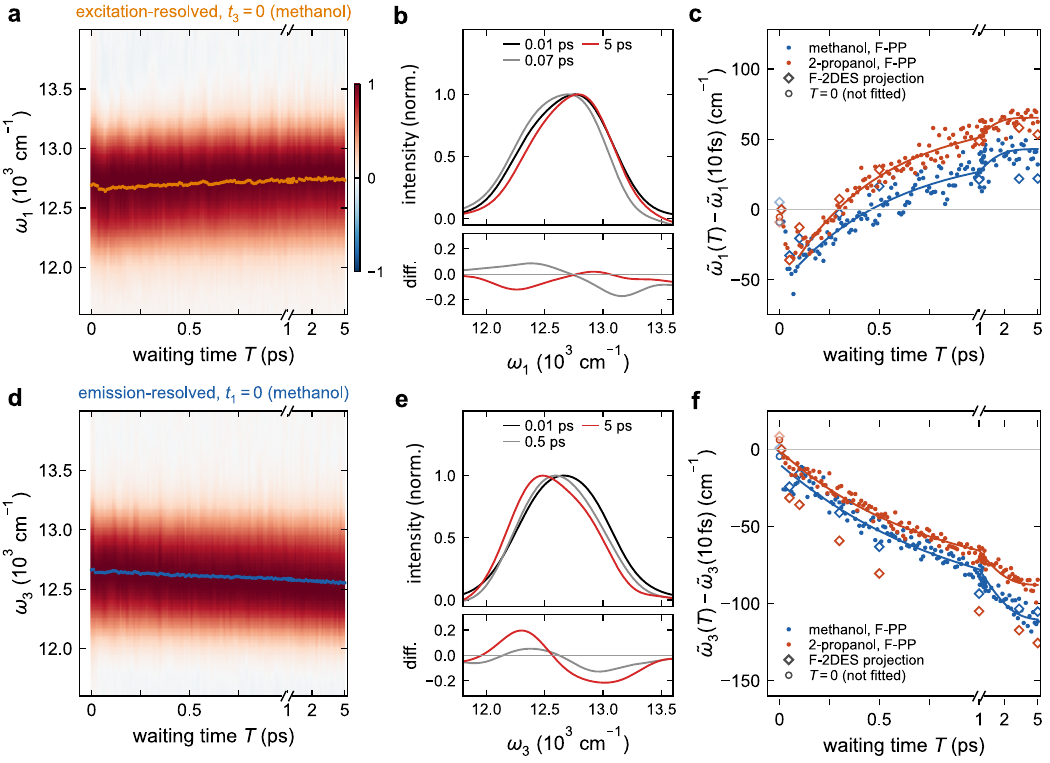}
	\caption{\footnotesize \textbf{Waiting time evolution of the excitation- and emission-resolved F-PP spectra.} (a) Excitation-resolved ($t_3=0$) F-PP spectra of IR-125 in methanol. The spectra are normalized to their positive maximum at each waiting time and shown on a common color scale; orange points indicate the fitted peak frequencies. (b) Representative normalized excitation spectra at $T=10$, 70, and 5000~fs (top) and their differences from the normalized spectrum at 10~fs (bottom). (c) Excitation peak shifts $\widetilde\omega_1(T)-\widetilde\omega_1(10\,\mathrm{fs})$ for methanol (blue) and 2-propanol (red). Filled circles represent F-PP measurements, and open diamonds the excitation projections of the independently recorded F-2DES spectra, each referenced to its own value at 10~fs. Solid curves are single exponential fits to the F-PP data for $T\geq100$~fs, excluding the initial redward excursion. (d) Emission-resolved ($t_1=0$) F-PP spectra of IR-125 in methanol, displayed as in (a), with blue dots indicating the fitted peak frequencies. (e) Representative normalized emission spectra at $T=10$, 500, and 5000~fs (top) and their differences from the normalized spectrum at 10~fs (bottom). (f) Emission peak shifts $\widetilde\omega_3(T)-\widetilde\omega_3(10\,\mathrm{fs})$ for methanol and 2-propanol, with symbols as in (c); solid curves are single exponential fits for $T\geq10$~fs. Open circles indicate the $T=0$ measurements, which are excluded from the fits. Waiting time axes in (a), (c), (d), and (f) are linear to 1~ps and logarithmic thereafter, as indicated by breaks.}
	\label{fig:fig3}
\end{figure}
We next examine the two zero-delay F-PP spectra measured independently of the full F-2DES spectra (Figure~\ref{fig:fig3}). By fixing either $t_3=0$ or $t_1=0$, only one coherence delay is scanned at each waiting time, enabling substantially denser sampling of the relaxation dynamics. The independently measured F-PP spectra reproduce the principal spectral evolution observed in the corresponding frequency axis projections of the full F-2DES measurements, supporting their interpretation as reduced dimensional representations of the 2D response (\as{Supporting Information, Section~S5}).

In contrast to the stationary excitation projection predicted by the ideal impulsive Gaussian bath model (shown in Figure~\ref{fig:fig1}c), the measured excitation-resolved F-PP spectra exhibit a distinct waiting time dependence (Figure~\ref{fig:fig3}a,c). The peak initially shifts to lower frequency, with maximum redward excursions of approximately 60~cm$^{-1}$ in methanol and 35~cm$^{-1}$ in 2-propanol around 70~fs, followed by a blue shift on a characteristic timescale of approximately 0.5~ps. The normalized difference spectra (Figure~\ref{fig:fig3}b) reveal an initial redistribution of spectral weight toward lower excitation frequencies, which reverses at longer waiting times. Similar trends appear in the excitation axis projections of the independently measured F-2DES spectra. Moreover, the initial shift substantially exceeds the drift of the simultaneously recorded linear excitation signal, whose peak changes by less than 4~cm$^{-1}$ relative to its 10 fs value within the first 150~fs. This evolution is not captured by the single-transition Gaussian bath model. Previous studies of IR-125 have reported vibrational relaxation and excitation energy-dependent spectral inhomogeneity\cite{Yu2002,ParkJoo2009}. Such effects, together with possible incomplete cancellation of ESA pathways\cite{Kuhn2020,MalyMancal2018,Maly2023}, may contribute to the observed dynamics. Although the present measurements do not resolve these mechanisms, the excitation-resolved F-PP dynamics provide a useful diagnostic of departures from the idealized response model, particularly in more complex systems involving multiple electronic transitions or energy transfer.


The emission-resolved F-PP spectra, in contrast, exhibit a progressive red shift with increasing waiting time (Figure~\ref{fig:fig3}d--f), consistent with the dynamic Stokes shift associated with excited-state solvation\cite{Hao2025,Maroncelli1987,Horng1995,Joo1996}. The normalized difference spectra (Figure~\ref{fig:fig3}e) show a corresponding redistribution of relative spectral intensity from the high- to the low-frequency side of the band. The emission projection peak, $\widetilde\omega_3(T)$, shifts by approximately 112~cm$^{-1}$ in methanol and 85~cm$^{-1}$ in 2-propanol. These shifts are smaller than the steady state Stokes shifts, consistent with the presence of overlapping stationary GSB and red-shifting SE contributions in the measured projection rather than the isolated emission spectrum. The emission axis projections of the independently recorded F-2DES spectra exhibit similar relaxation trends, although deviations of up to approximately 40~cm$^{-1}$ occur at intermediate waiting times in 2-propanol (Figure~\ref{fig:fig3}f). The characteristic relaxation times extracted from descriptive exponential fits to both F-PP peak trajectories are summarized in \as{Supporting Information, Section~S5}. Importantly, the measured emission peak trajectory provides the experimentally accessible relaxation observable required for the IvCLS prediction in eq~\ref{eq:4}.


\begin{figure}[t!]
	\centering
	\includegraphics[width=\textwidth]{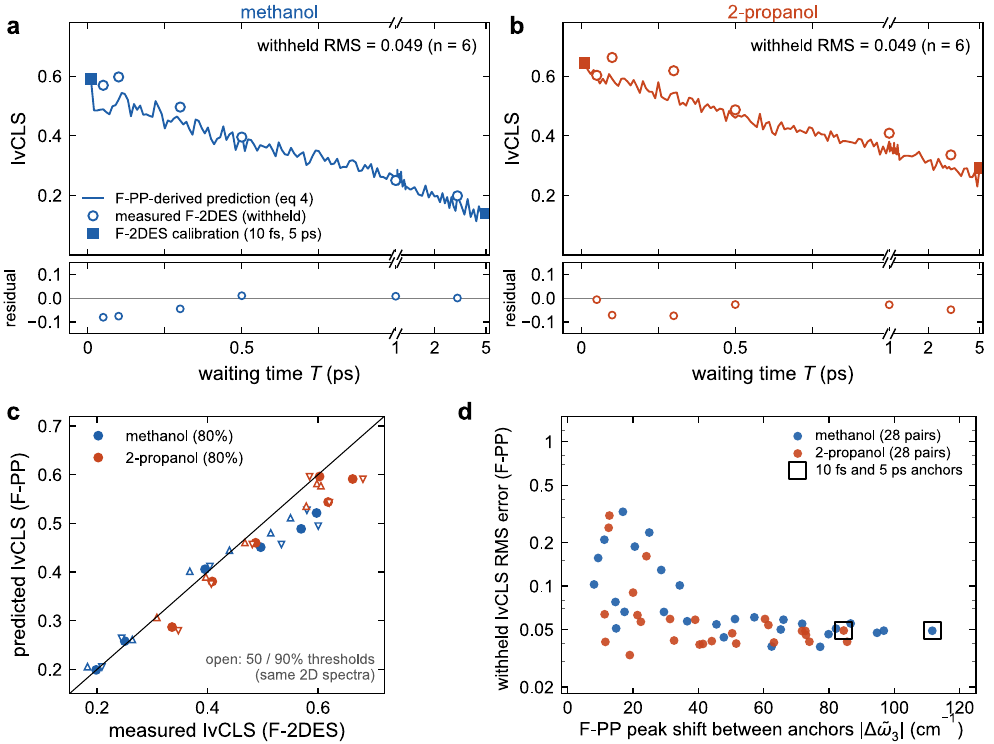}
	\caption{\footnotesize \textbf{Prediction of the F-2DES inverse center-line slope from the emission-resolved F-PP measurement.} (a,b) IvCLS predicted from the independently measured emission-resolved F-PP trajectory in (a) methanol and (b) 2-propanol using eq~\ref{eq:4}. Filled squares mark the full F-2DES calibration values at $T=10$~fs and 5~ps, and open circles mark the six F-2DES values withheld from calibration. Lower panels show residuals (predicted minus measured IvCLS). (c) Predicted versus measured withheld IvCLS values for the 80\% slice selection threshold (filled circles) and the 50\%/90\% thresholds (open triangles), recalibrated independently for each threshold using the same two anchors. The diagonal denotes equality. The threshold variants are not independent measurements. (d) RMS errors at the six remaining waiting times for all 28 possible two anchor pairs per solvent, plotted against the absolute F-PP emission peak frequency difference between the calibration times. Open squares identify the 10-fs/5-ps pair. Two off-scale values for 2-propanol are omitted from the display for clarity (Supporting Information, Section~S6).} 
	\label{fig:fig4}
\end{figure}
We now examine whether the measured emission-resolved F-PP peak trajectory can predict the IvCLS obtained from full F-2DES (Figure~\ref{fig:fig4}). For each solvent, we apply eq~\ref{eq:4} using only two full 2D IvCLS values at $T_a=10$~fs and $T_b=5$~ps to determine the calibration coefficients. The remaining measured F-2DES spectra, spanning 50~fs to 3~ps, are withheld from calibration and provide a test of the prediction. The waiting time dependence is supplied entirely by the independently measured F-PP emission peak trajectory without imposing a functional form for the relaxation.

The predicted trajectories reproduce the principal IvCLS relaxation in both solvents (Figure~\ref{fig:fig4}a,b), with root-mean-square (RMS) deviations of approximately 0.049 in both methanol and 2-propanol at the six withheld waiting times. These correspond to approximately 11\% and 14\% of the respective IvCLS changes between the calibration points. The largest differences occur at early waiting times: the prediction underestimates the measured IvCLS by up to 0.081 in methanol at 50~fs and by 0.074 in 2-propanol at 300~fs. Thus, the F-PP peak shift captures the dominant relaxation, although it does not reproduce exactly every fluctuation of the measured 2D line shape slope. Nevertheless,the predicted and measured IvCLS values remain strongly correlated across the withheld points, with Pearson coefficients of 0.989 and 0.978 for methanol and 2-propanol, respectively (Figure~\ref{fig:fig4}c). Repeating the calibration with 50\% and 90\% center line fitting thresholds preserves the overall relationship, although the numerical prediction errors depend on the selected spectral region. The predicted dynamics also retain the larger residual IvCLS offset observed in 2-propanol, consistent with its more persistent frequency correlations. Detailed comparisons of the predicted and measured IvCLS values, their residuals, correlation coefficients, and fitted relaxation parameters are provided in the \as{Supporting Information, Section~S6}.

We further examine the sensitivity to calibration point selection by repeating the analysis for all $\binom{8}{2}=28$ possible pairs of nonzero $T$ delay F-2DES measurements in each solvent, evaluating the prediction at the remaining $T$ points. Figure~\ref{fig:fig4}d plots the resulting RMS errors against the emission peak frequency difference, $|\widetilde\omega_3(T_b)-\widetilde\omega_3(T_a)|$, between the two calibration points. Large errors occur when the emission-peak frequencies at the calibration times are similar, because the small denominator in eq~\ref{eq:4} makes the calibrated relationship sensitive to variations in the measured peak positions and IvCLS values. In contrast, the errors generally decrease with increasing spectral separation, ranging from approximately 0.038 to 0.055 when the emission peaks differ by more than 70~cm$^{-1}$ in the present datasets. The selected 10 fs and 5 ps calibration points span differences of approximately 112 and 85~cm$^{-1}$ in methanol and 2-propanol, respectively. Comparable prediction errors are obtained when the early calibration point is moved to 50 or 100~fs while retaining the 5 ps reference. These results suggest a practical criterion for selecting calibration times: the emission-resolved F-PP trajectory can be measured first to identify waiting times that span a substantial spectral shift. Once calibrated, the IvCLS dynamics can be sampled densely using only the emission-resolved F-PP measurement, substantially reducing the acquisition requirements. For the 149 waiting times between 0 and 5~ps sampled in the present experiments, two full F-2DES calibration spectra and one emission-resolved F-PP scan require approximately 20-fold fewer sampled delay points than a complete F-2DES waiting time series. Even when accounting for the three F-PP repetitions used in the present analysis, the reduction is approximately eightfold (Supporting Information, Section~S6). 

The correspondence between the F-PP-derived and measured IvCLS dynamics of IR-125 in methanol and 2-propanol suggests that excited-state spectral relaxation and spectral diffusion reflect sufficiently similar environmental relaxation memories. This correspondence does not necessarily imply a single microscopic bath coordinate. Supporting cumulant calculations yield prediction errors of 3--5\% of the IvCLS change for the selected single- and two-component baths in which frequency fluctuations and Stokes-shift relaxation arise from the same bath. Increasing the relative GSB contribution or introducing additional frequency fluctuation contributions to broadening without a corresponding Stokes-shift phase increases the prediction error (\as{Supporting Information, Section~S7}). These calculations illustrate the sensitivity of the calibrated relationship to pathway weights and the correspondence between the two relaxation observables. Other factors, including incomplete ESA cancellation and restricted excitation bandwidth, may further affect its applicability\cite{Kuhn2020,Maly2021,Nowakowski2018}. Moreover, the reduced dimensional projections do not independently determine the full 2D frequency correlations or distinguish their homogeneous and inhomogeneous broadening contributions. Extension of the approach to systems with multiple electronic transitions or energy transfer, where action-detected spectra may contain substantial stationary contributions\cite{Javed2024,Charvatova2025,Edo2026JPCl}, will therefore require further investigation.

In summary, the emission-resolved F-PP spectrum, the detection-axis projection of the F-2DES spectrum, retains information on the dynamic Stokes shift. Calibrating its peak frequency trajectory with two full F-2DES spectra enables prediction of the waiting time dependence of the 2D inverse center-line slope. The prediction is tested against six withheld IvCLS measurements per solvent for IR-125 in methanol and 2-propanol, without assuming a temporal relaxation function. Beyond reducing the sampling requirements, the approach exploits the physical connection between frequency-memory loss and excited-state spectral relaxation, established in earlier studies of solvation dynamics\cite{FlemingCho1996,MaroncelliFleming1988,Joo1996,BagchiJana2010}. Building on the ability of fluorescence-detected pump--probe spectroscopy to resolve excited-state spectral dynamics\cite{Maly2021,Hao2025}, our results demonstrate that these reduced-dimensional measurements can also provide access to calibrated observables of two-dimensional spectral diffusion. While the emission-resolved projection provides the trajectory for the IvCLS prediction, the excitation-resolved projection offers a complementary diagnostic of departures from the idealized response model. This combination is particularly relevant to fluorescence-detected spectroscopy, where sensitivity and compatibility with microscopy provide opportunities to investigate heterogeneous molecular environments and spatially varying excited-state dynamics\cite{Tiwari2018}. Rather than replacing full F-2DES, the proposed strategy provides a route to densely sampled spectral-diffusion measurements with reduced acquisition requirements, potentially benefiting investigations of photolabile samples, systematic measurements under varying environmental conditions, and spatially resolved studies of functional molecular materials.

%

\begin{acknowledgement}
The authors thank Dr. Qi Shi and Dr. Yanmei He for helpful discussions on sample preparation. A.S. acknowledges a research fellowship from STINT, the Swedish Foundation for International Cooperation in Research and Higher Education (PS2024-9486). T.P. acknowledges research funding from the Swedish Foundation for Strategic Research (IS24-0005) and the Olle Engkvist Foundation (235-0422).
\end{acknowledgement}

\begin{suppinfo}
Experimental setup, phase-sensitive signal extraction, sample preparation and data processing; fluorescence-detected response pathways and simulation model; full F-2DES spectra and inverse center-line slope analysis; comparison of independently measured F-PP spectra with F-2DES marginals; numerical validation of the two anchor IvCLS prediction, calibration sensitivity; and model calculations examining the applicability of the calibrated mapping.
\end{suppinfo}

\section*{Author Declarations}
\subsection*{Conflict of Interest}
The authors have no conflicts to disclose.
\section*{Data Availability}
The data that support the findings of this article are available from the corresponding author upon reasonable request.

\bibliography{refs}

\end{document}